\documentclass[10pt,conference]{IEEEtran}
\usepackage[T1]{fontenc}
\usepackage{amsmath,amssymb,booktabs,array}
\usepackage{graphicx}
\usepackage{xcolor}
\definecolor{findingborder}{gray}{0.60}
\newcommand{\finding}[2]{%
  \par\noindent
  \begingroup
  \setlength{\fboxrule}{0.4pt}%
  \setlength{\fboxsep}{3pt}%
  \fcolorbox{findingborder}{white}{%
    \parbox{\dimexpr\linewidth-2\fboxsep-2\fboxrule\relax}{%
      \raggedright\textbf{Finding #1.}\enspace #2}}%
  \endgroup\par
}
\usepackage[hidelinks]{hyperref}
\hypersetup{pdftitle={When Is Context Reuse Worthwhile in Collaborative LLM Workflows?},
  pdfauthor={Zezhong Ren, Yuan Li, Yuqing Zhang, Charles Zhang}}
\makeatletter
\def\ps@arxivpreprint{%
  \let\@oddhead\@empty\let\@evenhead\@empty
  \def\@oddfoot{\parbox[b]{\textwidth}{\centering\normalfont\footnotesize
    This work has been submitted to the IEEE for possible publication.\\
    Copyright may be transferred without notice, after which this version may no longer be accessible.\par}}%
  \let\@evenfoot\@oddfoot}
\makeatother
\title{When Is Context Reuse Worthwhile\\in Collaborative LLM Workflows?}
\author{
\IEEEauthorblockN{Zezhong Ren\IEEEauthorrefmark{1}, Yuan Li\IEEEauthorrefmark{2}, Yuqing Zhang\IEEEauthorrefmark{1}, and Charles Zhang\IEEEauthorrefmark{3}}
\IEEEauthorblockA{\IEEEauthorrefmark{1}University of Chinese Academy of Sciences, Beijing, China \quad Email: \{renzezhong@outlook.com, zhangyq@ucas.ac.cn\}\\
\IEEEauthorrefmark{2}Zhongguancun Laboratory, Beijing, China \quad Email: lydorazoe@gmail.com\\
\IEEEauthorrefmark{3}Tsinghua University, Beijing, China \quad Email: charles@vul337.team}
}
\begin{document}
\maketitle
\thispagestyle{arxivpreprint}

\begin{abstract}
Collaborative large language model (LLM) workflows often involve multiple roles processing the same document. Reordering prompts to expose shared prefixes can reduce redundant computation. However, it may also change intermediate responses and affect downstream decisions. This raises a challenge in balancing efficiency and answer quality across collaborative roles.

We present an empirical study of context reuse in collaborative LLM workflows. We evaluate fixed and adaptive prompt layouts on question answering and natural language inference tasks. On reorderable COVID-QA inputs, fixed sharing reduces end-to-end time by 37.96\%. Mean F1 rises by 0.24 percentage points, although its confidence interval allows a loss beyond the prespecified margin. Of the runs that originally earned full credit, 7.91\% lose it. All six adaptive layout policies reduce execution time, but none meet the predefined quality criteria during calibration. Further analysis shows that computational savings are more predictable than answer quality. These findings highlight the importance of workflow-level quality assessment when optimizing context reuse in collaborative LLM systems.
\end{abstract}

\section{Introduction}
Large language models (LLMs) support collaborative tasks from meeting summarization to representing participants in discussions~\cite{meetsumaid,meetingdelegate}. Several roles may need the same document. In contract review, an extractor finds a clause, a reviewer checks it, and a coordinator makes the final judgment. All three read the contract. Different instructions at the start of their prompts can require the system to encode it repeatedly~\cite{promptcache}, delaying the final answer~\cite{waiting}.

When prompts begin with the same text, SGLang can reuse the computation for that shared opening~\cite{sglang}. Placing the contract before role-specific instructions gives the three roles a longer shared opening. MORTIS reorders prompt components to expose shared prefixes and reports comparable accuracy across layouts~\cite{mortis}. Prompt Choreography reuses message encodings and fine-tunes the model to mitigate output changes~\cite{choreography}. Reordering the extractor's prompt may change which clause it highlights for the reviewer. Even when the reviewer reads the same contract in the same order, that different emphasis may change its assessment and, in turn, the coordinator's final judgment. Gains on some answers can offset losses on others, leaving average quality nearly unchanged. \emph{How much time does reordering save across the workflow, and which previously full-credit answers lose credit? Can a different incoming answer change a role's response even when its own layout stays fixed?}

\begin{figure*}[!t]
\centering
\includegraphics[width=\textwidth]{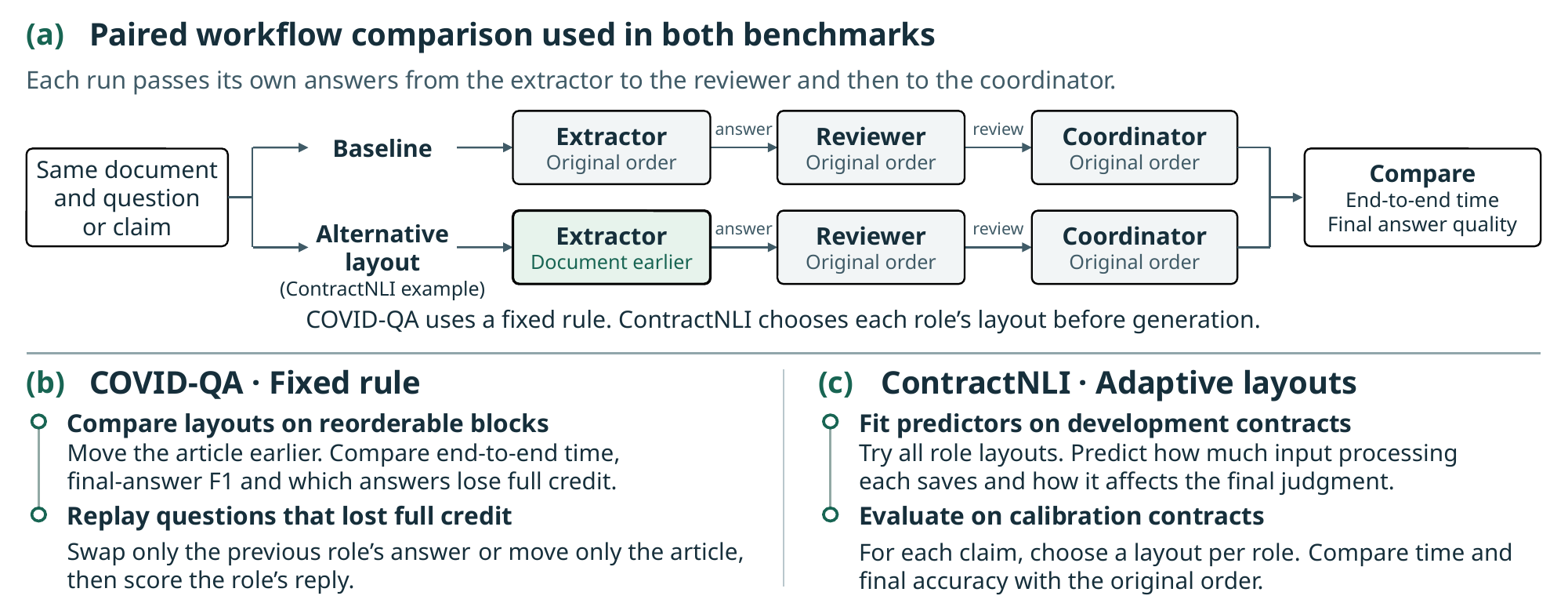}
\caption{Study design. (a) Both benchmarks compare complete workflows. The illustrated alternative moves the document only for the extractor in a ContractNLI example. (b) COVID-QA compares layouts on reorderable blocks and replays individual roles on questions that lost full credit. (c) ContractNLI tests learned layout choices on calibration contracts.}
\label{fig:study-overview}
\end{figure*}

Figure~\ref{fig:study-overview}(a) shows the comparison shared by both studies. We run the same input in the original and alternative layouts. Each run passes its own extractor answer to the reviewer and its own review to the coordinator. On COVID-QA~\cite{covidqa}, we compare time and final answers on the blocks where the shared article can move earlier. A reviewer may then see both a reordered prompt and a different extractor answer. To distinguish these effects, we replay one role at a time, changing only the layout or only the incoming answer (panel~b). ContractNLI~\cite{contractnli} calls each claim a \emph{hypothesis}. The roles decide whether the contract supports the claim, contradicts it, or does not address it. For each claim, we learn which roles should read the contract earlier and test those choices against time and accuracy criteria on calibration contracts (panel~c).

This study makes three contributions.
\begin{itemize}
\setlength{\itemsep}{0pt}
\item \textbf{End-to-end evaluation of time and answer retention.} Paired runs on reorderable QA inputs show that a 37.96\% time saving and a small rise in mean F1 can coincide with losses on previously full-credit answers.
\item \textbf{Diagnosis of cross-role effects.} Controlled replays on selected questions show that changing either a role's layout or the answer it receives can alter its output while the other is held fixed.
\item \textbf{Calibration of adaptive layout policies.} All six policies saved time on separate contracts, yet none established that accuracy loss stayed within tolerance. One closely estimated token savings while mispredicting whether accuracy would improve.
\end{itemize}

\section{Request Contract and Workflow Policy}
Section~\ref{sec:permitted_layouts} defines where the caller permits the shared document to move and how answers pass between roles. Section~\ref{sec:role_layout_selection} explains how a policy chooses a permitted layout for each role before generation.

\subsection{Permitted layouts within a request}
\label{sec:permitted_layouts}
The caller supplies six user-request blocks with their boundaries, origins and movement permissions. In the \emph{canonical layout} $(P,R,H,D,Q,O)$, the blocks are policy $P$, role instructions $R$, prior response $H$, complete shared document $D$, question or claim $Q$, and output obligation $O$. The \emph{sharing-first layout} $(P,D,R,H,Q,O)$ moves only $D$ ahead of $R$ and $H$ and requires the caller's permission. Pinned requests keep the canonical layout. The first role uses a no-peer marker for $H$. System and developer messages remain outside this interface.

When the caller permits a move, the compiler reorders the blocks and checks that each block in the resulting prompt is byte-for-byte identical to its original text. If validation fails, it uses the caller's original prompt. Even when every block is preserved, changing the order can change a role's answer.

Each policy therefore passes its own extractor output to its reviewer and reviewer output to its coordinator, retaining capped or empty responses. A downstream role that keeps canonical order can still receive different evidence. The comparison captures both peer and cache changes.

\subsection{Layout selection across roles}
\label{sec:role_layout_selection}
To check whether confidential documents must be returned on request, a single LLM reads the full contract first as extractor, then as reviewer and finally as coordinator. Putting the contract before role-specific text can let later calls reuse a longer prefix. It can also change the extractor's answer and thus the evidence the reviewer receives. Before the first LLM call, can we choose layouts that save time while keeping final accuracy within a specified margin?

\emph{Learn from all eight layouts.} With two contract positions per role (Table~\ref{tab:role_layouts}), we test all \mbox{$2 \times 2 \times 2 = 8$} combinations on each development contract--claim pair against the original order. Two ridge-regression predictors learn from the change in final-label correctness and the fraction of uncached input tokens saved across roles. Their inputs $x$ are contract and claim lengths, negation frequencies and the fraction of distinct claim words in the contract.

Suppose an extractor-only move saves an estimated 10.00\% of uncached input tokens and a reviewer-only move saves 5.00\%. The \emph{additive predictor} would estimate 15.00\% for both moves. The \emph{joint predictor} learns adjustments to the sum of its single-role estimates for each pair of roles and for all three together.

\emph{Choose one layout for a new claim.} The policy keeps permitted layouts $m$ whose predicted accuracy loss is within its limit ($\widehat\ell(x,m)\leq\tau$). It selects the one with the greatest predicted token savings $\widehat s(x,m)$. The LLM then generates one response per role using the selected layouts. The original order gives zero predicted loss and savings. Ties favor fewer moves, then original placement at the first differing role.

\emph{Test the policy on calibration contracts.} Three loss limits ($\tau=0.00,0.03,0.10$) per predictor give six frozen policies. On 40 calibration contracts, a policy must save time to the final label and meet the accuracy margin both overall and on contract--claim pairs it reorders (Section~\ref{sec:cost_uncertainty}).

\begin{table}[t]
\centering\small
\caption{Contract position relative to role instructions and the preceding answer.}
\label{tab:role_layouts}
\begin{tabular*}{\columnwidth}{@{\extracolsep{\fill}}lll@{}}
\toprule
Role & Original order & Contract moved forward\\
\midrule
Extractor & Instructions, start marker, & \textbf{Contract}, instructions,\\
          & \textbf{contract} & start marker\\[2pt]
Reviewer  & Instructions, extractor's & \textbf{Contract}, instructions,\\
          & answer, \textbf{contract} & extractor's answer\\[2pt]
Coordinator & Instructions, reviewer's & \textbf{Contract}, instructions,\\
            & answer, \textbf{contract} & reviewer's answer\\
\bottomrule
\end{tabular*}
\end{table}

The request contract determines which moves are permitted. Both the fixed rule and the learned policies must respect those permissions, and each workflow passes its own answers to the next role.

\section{Study Design and Measurement}
In Fig.~\ref{fig:study-overview}(b), we track which originally full-credit answers lose credit when the article moves earlier. In panel~(c), we assess final-label accuracy on all claims and separately on those for which the policy moves the contract. Section~\ref{sec:study_comparisons} describes the paired runs and samples. Section~\ref{sec:cost_uncertainty} defines the time and quality measures.

\subsection{Layout comparisons and study samples}
\label{sec:study_comparisons}
We specified both protocols before selecting sources (Table~\ref{tab:studies}). Before inference on ContractNLI, we fixed the six candidates, the one-point accuracy margin and the rule for opening the final cohort. Predictor coefficients were frozen before calibration.

\begin{table}[t]
\centering\small
\caption{Samples and LLM calls analyzed for layout effects. Each QA question runs twice per layout across two layouts and three roles. ContractNLI uses the same 17 claims per contract.}
\label{tab:studies}
\setlength{\tabcolsep}{2pt}
\begin{tabular*}{\columnwidth}{@{\extracolsep{\fill}}llr@{}}
\toprule
Study stage & Sample & LLM calls\\\midrule
COVID-QA fixed rule & 24 groups, 231 questions & 2,772\\
COVID-QA cross-role replay & 8 loss cases + 4 controls & 480\\\midrule
ContractNLI development & 16 contracts, 272 pairs & 6,528\\
ContractNLI calibration & 40 contracts, 680 pairs & 18,360\\
\bottomrule
\end{tabular*}
\end{table}

\emph{COVID-QA tests a fixed rule.} We selected 32 previously unused, budget-eligible source groups by hash rank, without using reference answers or model outputs, and retained all 284 questions in those groups. We paired them into 16 blocks, alternating questions between the two documents in each block. Each condition ran twice with a fresh cache per block and repeat. We reversed question order on the second repeat and alternated condition order.

\emph{Check backend repeatability.} One quarter of the blocks (every fourth block) required the original order in both conditions. On these four blocks, we ran each of the 53 questions twice per condition. Within each repeat, we paired calls from the two conditions for the same question and role. Across three roles, this gave $53 \times 2 \times 3 = 318$ pairs. In every pair, the serialized prompts and the output text were identical. This agreement provides a repeatable baseline for the layout comparisons under the tested Qwen3-8B configuration. We report reordering effects on the remaining 12 blocks, where each question ran once per layout in each repeat.

\emph{ContractNLI tests learned policies.} We fit predictors on 16 development contracts and compare six frozen policies on 40 calibration contracts~\cite{contractnli}. Within blocks, we alternate between two contracts. We rotate policy order across blocks and reset the cache before each policy starts a block. Controls use original order ($000$), full sharing ($111$) or the fastest eligible fixed layout from development. We reserved another 40 groups for final evaluation.

We group 607 records into 588 source groups by exact match or transitive five-gram overlap (Jaccard $\geq 0.80$ or shorter-text containment $\geq 0.90$). We exclude groups spanning splits and hash-rank the rest using inputs alone. All contract--claim pairs fit without truncation. Reference fields are accessible during JSON decoding and are excluded from ranking. With scaled log lengths and an intercept, separate ridge fits (penalty one) use 18 additive or 42 joint coefficients per outcome.

\subsection{Workflow time and final-answer quality}
\label{sec:cost_uncertainty}
\emph{Time to the final answer.} We divide total workflow time under the alternative by the time under the original order. Both include layout decisions, rendering, serialization, generation, validation and handoffs through the coordinator. For each call $j$ the server reports input tokens $P_j$ and reused tokens $C_j$, giving uncached work $U=\sum_j(P_j-C_j)$. Harness time adds token checks and cache resets. Preparation, startup, journal fsync, fitting, scoring and publication are separate. Development and calibration calls count as setup. A sensitivity check charges decision time only to learned policies.

We run Qwen3-8B~\cite{qwen3technicalreport} in BF16 on a dedicated RTX 4080 SUPER with SGLang 0.5.9, one request at a time. The server uses an 8,192-token context, a static memory fraction of 0.80, temperature zero and seed seven, with thinking disabled. We reserve space for incoming answers. Output limits are 256 tokens per QA role and 96/64/12 for the three NLI roles. We check token identities and budgets, log each submission and generate once per call. Errors halt collection. Capped responses pass to the next role and remain in the analysis.

\emph{Final-answer quality.} For QA we use SQuAD-style scoring~\cite{rajpurkar2016squad}. We take the highest normalized token-overlap F1 across reference answers and report exact match as a secondary measure. For NLI the coordinator must match the reference label (Entailment, Contradiction or NotMentioned). Invalid labels count as wrong. Confusion counts, recall and pooled macro-F1 describe class differences. Evidence spans and expert legal judgment remain unmeasured.

\emph{Time and quality together.} We report quality changes in percentage points (pp). We require an upper time bound below 100.00\% of the original time and a lower quality bound above $-1.00$ pp. The QA protocol designated the 16-block mixture as primary and prespecified both permission strata. Here we apply the same margin to the 12 reorderable blocks. NLI requires the accuracy bound both overall and on contract--claim pairs with a move, covering at least eight two-contract blocks. Each family keeps its fastest qualifier or reverts to $000$. Only a qualifying joint policy with a move triggers final evaluation.

We match layouts by QA question or contract--claim pair and average QA repeats within questions, samples within source groups and groups within blocks. Resampling whole two-document blocks with replacement~\cite{fieldwelsh2007} preserves the paired runs and their cache histories. We use 100,000 draws (QA/development seed 20261115, calibration seed 20261116), with 95.00\% QA intervals and a one-sided calibration tail of $0.05/6$ for six candidates. Few blocks or zero-variance subgroups limit these approximate bounds.

For runs with original F1 of one or a correct NLI label, we report the fraction losing full credit and count distinct affected samples. The loss interval requires positive denominators in at least 99.00\% of bootstrap draws. Readers can assess other margins from the bounds. Individual answers, unchanged layouts and rare classes have no separate guarantee. Clinical or legal use needs its own tolerance and answer-retention criterion.

\section{Results}
Sections~\ref{sec:qa_fixed}--\ref{sec:qa_replay} test fixed sharing on COVID-QA and replay selected cases. Sections~\ref{sec:nli_qualification}--\ref{sec:nli_diagnosis} test learned layouts on ContractNLI and trace errors in predicted accuracy.

\subsection{Fixed sharing saves time on COVID-QA}
\label{sec:qa_fixed}
In the prespecified primary analysis of all 16 blocks, including four that kept the original order, workflow time fell by 29.89\% and mean F1 changed by $+0.18$ pp (95.00\% CI $[-0.85, 1.43]$), meeting both criteria. On the 12 reorderable blocks, moving the shared article earlier reduced uncached input tokens by 92.42\% and cut end-to-end time by 37.96\% (Table~\ref{tab:workflow}). Mean final F1 rose from 63.87\% to 64.11\%, but the confidence interval for that change allows a decline larger than the prespecified 1.00 pp margin.

\begin{table}[t]
\centering\small
\caption{COVID-QA results on 231 questions in 12 reorderable blocks. Changes are relative to the original order. F1 is balanced by block and source. Full-credit loss is the share of originally full-credit runs that lost credit.}
\label{tab:workflow}
\begin{tabular*}{\columnwidth}{@{\extracolsep{\fill}}lrr@{}}
\toprule
Outcome & Estimate & 95.00\% interval\\\midrule
Workflow time saved (\%) & 37.96 & $[33.37, 43.42]$\\
Mean final F1 change (pp) & $+0.24$ & $[-1.14, 1.90]$\\
Full-credit loss (\%) & 7.91 & $[0.00, 14.35]$\\
\bottomrule
\end{tabular*}
\end{table}

Of 177 runs that earned full credit in the original order, 14 lost credit after reordering. These losses spanned eight questions. No role reached its output cap in any affected run. On one such question, the extractor added observations from the article to the risk factor named in the reference answer. The reviewer and coordinator retained those details, lowering the final answer's token precision.

\finding{1}{A workflow can run faster and show a small gain in mean F1 even as some previously full-credit answers lose credit.}

\subsection{QA replay with the layout or prior answer held fixed}
\label{sec:qa_replay}
In the preceding example, the reviewer's prompt order and the answer it received both changed. To distinguish their effects, we analyze the replays for all eight questions that lost full credit in the reorderable blocks. Each replay stops at the role being tested.

On these eight loss cases, moving the article earlier while holding the role's input content fixed lowered its F1 in 33 of 80 paired cold-cache comparisons. With layout and cache condition fixed, 68 of 128 downstream comparisons used different incoming answers from the two layouts. Using the sharing-first answer lowered downstream F1 in 56 of those 68. After checking agreement under a common block-level cache-reset schedule in Section~\ref{sec:study_comparisons}, we tested each replay prompt with both a cold and a warm cache. With identical prompts, cold and warm runs returned identical text in 160/160 comparisons on the eight loss cases and 158/160 on the eight retained-credit controls. Both differences occurred at the extractor.

Four controls came from blocks that required the original order. The four retained-credit controls from the reorderable blocks had identical incoming answers in all 64 downstream comparisons. These counts describe role responses on questions selected by outcome. The replays used different cache histories from the full workflows.

\finding{2}{Changing either a role's prompt layout or the answer it receives from the preceding role can alter its output, even when the other is held fixed.}

\subsection{ContractNLI policies save time but do not qualify}
\label{sec:nli_qualification}
All six policies met the time criterion on the calibration contracts. None established that accuracy loss stayed within the allowed margin, either overall or on claims whose layout changed (Table~\ref{tab:policy}).

\begin{table}[t]
\centering\small
\caption{ContractNLI calibration relative to the original order. Qualification requires an upper time bound below 100.00\% and accuracy-change lower bounds above $-1.00$ pp, overall and on reordered claims (one-sided tail $0.05/6$). Lost counts previously correct labels lost. Both $111$ rows use full sharing in separate runs because it was the fastest eligible fixed layout in development.}
\label{tab:policy}
\setlength{\tabcolsep}{2pt}
\begin{tabular}{@{}lrrrrrr@{}}
\toprule
 & & \multicolumn{2}{c}{Time (\%)} & \multicolumn{2}{c}{Bounds (pp)} & \\
\cmidrule(lr){3-4}\cmidrule(lr){5-6}
Policy ($\tau$) & Acc. (\%) & Est. & Upper & All & Moved & Lost/464\\\midrule
Canonical & 68.24 & 100.00 & --- & --- & --- & ---\\
Sharing $111$ & 66.03 & 75.69 & 78.98 & -6.03 & -6.03 & 68\\
Best fixed $111$ & 66.03 & 75.73 & 79.03 & -6.03 & -6.03 & 68\\\midrule
Joint, $0.00$ & 66.76 & 83.53 & 85.41 & -4.85 & -5.16 & 60\\
Joint, $0.03$ & 66.03 & 78.66 & 81.09 & -5.88 & -5.88 & 66\\
Joint, $0.10$ & 66.03 & 75.89 & 79.12 & -6.03 & -6.03 & 68\\
Additive, $0.00$ & 67.79 & 84.21 & 86.09 & -3.97 & -4.28 & 53\\
Additive, $0.03$ & 66.32 & 78.88 & 81.27 & -5.88 & -5.88 & 65\\
Additive, $0.10$ & 66.18 & 76.59 & 79.77 & -5.88 & -5.88 & 68\\
\bottomrule
\end{tabular}
\end{table}

Mean accuracy fell by 0.44 pp for the strictest additive policy, within the 1.00 pp margin. Its lower confidence bound for the change was $-3.97$ pp. Both families therefore reverted to the original order, and the reserved contracts were never evaluated.

\finding{3}{A faster policy can show an average accuracy loss within tolerance on calibration data while its confidence bound still allows a larger loss.}

\subsection{Both predictors miss accuracy losses under full sharing}
\label{sec:nli_diagnosis}
\begin{figure*}[t]
\centering
\includegraphics[width=\textwidth]{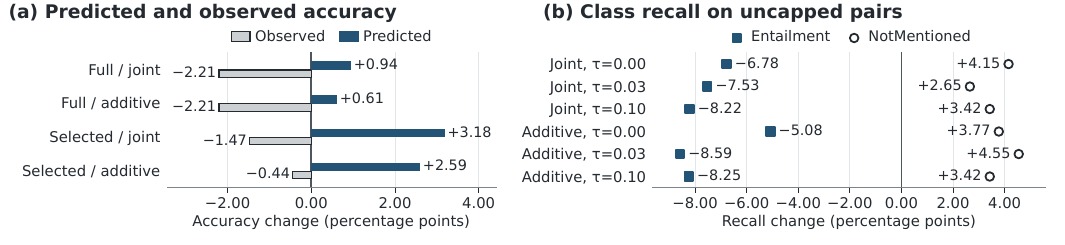}
\caption{Changes from the original order on ContractNLI. (a) The 680 contract--claim pairs include 336 Entailment, 60 Contradiction and 284 NotMentioned cases. Both predictors score the same full-sharing run. Selected layouts use $\tau=0.00$. (b) Recall uses class-specific counts among 609--616 contract--claim pairs per policy for which neither run reached an output cap.}
\label{fig:policy_diagnostics}
\end{figure*}

On the calibration contracts, we checked both predictors without refitting them. Even with the layout fixed to full sharing for all roles, both predicted an accuracy gain where accuracy fell (Fig.~\ref{fig:policy_diagnostics}(a)). The strictest joint policy predicted 71.30\% savings in uncached input tokens per contract--claim pair on average, close to the 69.09\% observed. For those same layout choices, it predicted a 3.18 pp accuracy gain, but accuracy fell by 1.47 pp.

Across all six policies, recall fell for claims supported by the contract and rose for claims it did not address (Fig.~\ref{fig:policy_diagnostics}(b)). Each comparison uses that policy's paired runs in which neither workflow reached an output cap, so the class differences are descriptive.

\finding{4}{A layout policy can closely estimate savings in uncached input tokens and still predict the wrong direction of change in final-answer accuracy.}

\section{Implications for Layout Selection}
Moving the shared document earlier in one role's prompt can change the answer it passes to the next role. How, then, should a workflow designer assess whether the time saved is worth the risk to the final answer?

\subsection{Evidence for adopting a layout change}
\label{sec:adopt_layout}
\emph{Follow each layout's answers from one role to the next.} In the QA example, the reviewer and coordinator retained details the extractor had added, lowering the final answer's token precision. Giving the reviewer the extractor's answer from the original layout would hide that effect. For each layout, pass each role's answer to the next, score the final answer, and measure total time through the coordinator, including selection, verification and any discarded generations or fallback. Report setup time separately.

\emph{Check the requests that change.} On reorderable QA inputs, mean F1 rose even as some previously full-credit answers lost credit (Table~\ref{tab:workflow}). Report which answers regress alongside the mean and its uncertainty.

\emph{Test predictions before adoption.} Even with full sharing fixed, both ContractNLI predictors forecast a gain where accuracy fell (Fig.~\ref{fig:policy_diagnostics}(a)). Check predictions on fixed layouts, then test the frozen policy on separate contracts. Inspect class-specific gains and losses (Fig.~\ref{fig:policy_diagnostics}(b)). Neither family qualified, so both reverted to the original order (Table~\ref{tab:policy}).

\subsection{Scope and limitations}
\label{sec:layout_limits}
\emph{Workloads and outcomes.} Both tasks used the same three-role sequence and model, with permissions and prompts we supplied. The QA estimates apply to inputs on which the caller permits reordering. QA scores measure reference overlap, so a loss can reflect extra supported detail as well as a substantive error. We measured serial execution on a shared OS. Expert judgment, concurrent throughput and effects on human collaboration remain open.

\emph{Prediction error.} Limited input features or differences between development and calibration contracts could explain the errors. Twenty calibration blocks and rare events limit precision. The same 17 claims recur across contracts, so the class-level recall changes may concentrate in particular claims. Lexical grouping can miss related texts, and model pretraining exposure is unknown.

\section{Related Work}
\emph{Which answers retain full credit when reuse saves time?} Serving systems reuse computation for shared prefixes, prompt modules, or document chunks~\cite{sglang,relational,promptcache,cacheblend}. MORTIS measures job completion time and compares task accuracy across three prompt layouts~\cite{mortis}. Prompt Choreography evaluates multi-agent accuracy and holds generated tokens fixed in its MATH timing comparison~\cite{choreography}. In our paired COVID-QA runs, each layout generates and passes on its own answers. We time the workflow that produced each scored answer and track which questions lose full credit even when mean F1 rises.

\emph{How does a layout change reach another role?} AFlow searches over workflows~\cite{aflow}, Optimas aligns component rewards with overall performance~\cite{optimas}, and KBC-Coop selects which roles participate~\cite{kbccoop}. Even with the model and roles fixed, responses can depend on formatting~\cite{formatspread}, evidence position~\cite{lostmiddle}, or cache state~\cite{cachedivergence}. A reviewer may also receive a different answer from the extractor. On selected QA questions, we replay a downstream role with its incoming answer fixed to measure the effect of moving the article, then switch incoming answers with layout and cache condition fixed. This separates the effect of a role's own layout from the effect of the answer it receives.

\emph{Can a policy predict when reuse is worthwhile?} Semantic caches weigh the cost saved by returning a stored answer against the risk that it no longer fits the request~\cite{vcache,multiturncache}. Our policies choose document placement, and every role generates a fresh answer. Learn then Test provides finite-sample risk guarantees for calibrated rules~\cite{ltt}. On separate ContractNLI contracts, we use approximate block-bootstrap bounds to test whether faster policies keep final accuracy within tolerance. Comparing predictions with outcomes reveals when a policy estimates token savings closely yet predicts the wrong direction of the accuracy change.

\section{Conclusion}
On the 12 reorderable COVID-QA blocks, moving the shared article earlier cut end-to-end time by 37.96\%. Mean F1 rose slightly, yet the confidence interval allowed a loss beyond the prespecified margin, and 7.91\% of runs that originally earned full credit lost it. On ContractNLI, all six adaptive policies saved time, but none established during calibration that the loss in final accuracy stayed within tolerance. One policy closely estimated token savings while predicting an accuracy gain where accuracy fell.

In a collaborative workflow, one role's answer becomes evidence for the next. Our QA replays showed that changing the incoming answer could change a downstream role's response even when its own layout stayed fixed. A layout's value therefore depends on the time the whole workflow saves and the final answers it preserves as roles act on one another's responses.

\section*{Acknowledgment}
We used generative AI to assist with the analysis of experimental results and to improve the clarity of the manuscript. We take responsibility for the results, their interpretation and the final text.
\bibliographystyle{IEEEtran}
\bibliography{references}
\end{document}